\documentclass[11pt,twoside]{article}
\usepackage{amscd,amsmath,amstext,amsfonts,amsbsy,amssymb,amsthm}
\usepackage{multicol,graphicx,enumerate}
\usepackage{array,multirow,longtable,slashbox}
\usepackage{fancyhdr,booktabs}
\usepackage{moresize}
\usepackage[authoryear,longnamesfirst]{natbib}
\usepackage[colorlinks,linkcolor = blue,citecolor = blue]{hyperref}
\usepackage{color,alltt}
\usepackage{authblk}
\usepackage[ddmmyyyy,hhmmss]{datetime}
\usepackage{rotating}
\usepackage{subcaption}
\usepackage{url}
\usepackage[margin = 2.5cm]{geometry}
\usepackage[width=.9\textwidth, font = small, labelfont = bf, labelsep = endash, textfont = it]{caption}

\providecommand{\newblock}{}

\newcommand{\bcr}{{\bf R}}

\newcommand{\btheta}{\mbox{\boldmath $\theta$}}

\newcommand{\ud}{\mathrm{d}}
\newcommand{\I}{\mathrm{I}}
\newcommand{\E}{\mathbb{E}}
\newcommand{\Var}{\mathbb{V}\mathrm{ar}}

\newcommand{\SIK}{\mathrm{SIK}}

\numberwithin{equation}{section}

\theoremstyle{definition} 
\theoremstyle{plain}

\theoremstyle{definition} 

\title{\textbf{A new separation index for diagnostic tests under umbrella or tree ordering}}

\author[1]{Gloria Remoli\thanks{gloria.remoli@unibo.it}}
\author[2,3]{Duc-Khanh To\thanks{tdkhanh@hcmus.edu.vn}}
\author[4]{Gianfranco Adimari\thanks{gianfranco.adimari@unipd.it}}
\author[1]{Monica Chiogna\thanks{monica.chiogna2@unibo.it}}

\affil[1]{Department of Statistical Sciences ``Paolo Fortunati'', University of Bologna, }
\affil[ ]{Via Belle Arti, 41; 40126 Bologna, Italy}
\affil[2]{Faculty of Mathematics and Computer Science, University of Science, Ho Chi Minh City, Vietnam}
\affil[3]{Vietnam National University, Ho Chi Minh City, Vietnam}
\affil[4]{Unit of Biostatistics, Epidemiology and Public Health - Department of Cardiac, Thoracic, Vascular Sciences and Public Health, University of Padova, Italy}
\date{ }

\providecommand{\keywords}[1]{{\small {\sc{Key words:}}} {\small #1}}

\begin{document}	
\maketitle
\vspace{-1.5cm}

\begin{abstract}
In medical research, diagnostic tests (or biomarkers) with continuous values are widely employed to attempt to distinguish between different classes of disease. For diseases with multiple classes, an important category of scenarios assumes tree or umbrella ordering, where the test measurement for one particular class is lower or higher than those for the other classes. In this paper, we propose a new separation index as a complement to more classical tools based on the receiver operating characteristic (ROC) analysis within the framework of tree or umbrella ordering. We also examine its connection with a specific classification rule. Related statistical inference is discussed; in particular, we propose simple estimation and interval estimation procedures, both in a parametric and a non-parametric setting. For these procedures, we provide theoretical justification and assess the behaviour in finite samples by means of simulation experiments. Finally, we apply the method to a real data problem.
\end{abstract}


\section{Introduction}
\label{sec:into}

The statistical evaluation of the accuracy of continuous diagnostic tests and biomarkers is a central problem in biostatistics and medical decision-making. In many modern biomedical applications, subjects cannot be adequately classified into only two homogeneous groups, such as healthy and diseased, but rather into multiple disease subclasses characterized by substantial biological heterogeneity. Examples arise naturally in oncology, neurobiology, transcriptomics, and precision medicine, where different disease states or molecular subtypes may exhibit markedly different biomarker distributions. In these settings, a key objective is to assess the ability of a biomarker to separate a reference population---typically healthy subjects---from a collection of heterogeneous disease classes.

Let $Y_1$ denote the test outcome for healthy individuals, and let $Y_2,\ldots,Y_K$ denote the outcomes associated with $K-1$ diseased classes. Classical multiclass ROC methodology is usually developed under the monotone stochastic ordering assumption
$$
Y_1 < Y_2 < \cdots < Y_K,
$$
which implies increasing disease severity across classes. Under this framework, ROC curves, ROC surfaces, and ROC manifolds represent standard tools for evaluating discrimination performance, together with associated summary measures such as the area under the ROC curve (AUC), the volume under the ROC surface (VUS), the hypervolume under the ROC manifold (HUM) and extensions of the Youden index. Statistical methodology for ROC analysis under monotone ordering is now extensive and well established; see, among others, \citet{pep}, \citet{zhou}, and \citet{nakas2023roc}.

However, in many applications involving numerous or biologically heterogeneous disease subclasses, monotone ordering may be unrealistic or difficult to justify scientifically. In such situations, weaker ordering assumptions are often more appropriate. Two important alternatives are umbrella ordering and tree ordering. Under umbrella ordering,
$$
Y_1 > (Y_2,\ldots,Y_K),
$$
healthy subjects tend to exhibit larger test values than all diseased classes, while no ordering is assumed among diseased subclasses. Under tree ordering,
$$
Y_1 < (Y_2,\ldots,Y_K),
$$
healthy subjects tend to exhibit smaller test values than diseased individuals, again without imposing any structure among disease subclasses. Under either framework, the inferential goal shifts from discriminating among all classes to evaluating the capability of the biomarker to separate one reference population from a  collection of unordered alternatives.

Several methodological contributions have addressed ROC analysis under umbrella or tree ordering. For three-class settings, \citet{nakas2007roc} proposed a suitable three-dimensional ROC representation together with the umbrella volume as a summary measure of discrimination accuracy. For the general multiclass setting, \citet{wang2016receiver} introduced the TROC representation and the corresponding area under the TROC curve (TAUC). Their proposal reduces the original multiclass problem to a two-class setting by replacing the unordered diseased classes with the summary variable
$$
Z=\min\{Y_2,\ldots,Y_K\}
$$
under tree ordering, and then constructing the ROC curve associated with the pair $(Y_1,Z)$. More recently, \citet{feng2019measuring} proposed the integrated tree false negative rate (ITFNR),
$$
P(Y_1 \ge W),
\qquad
W=\max\{Y_2,\ldots,Y_K\},
$$
as a complementary measure to the TAUC. Additional developments based on alternative planar ROC representations have been introduced by \citet{to2025new}, who proposed LTROC and UTROC curves together with associated area-based summary measures and inferential procedures.\\

Despite their usefulness, these approaches remain intrinsically linked to the ROC-analysis paradigm and typically rely on separate sensitivity- and specificity-type summaries, often derived from extremal comparisons among diseased populations. As a consequence, they may fail to fully capture the global multiclass structure and, primarily, to provide a single measure of the discriminative ability of the marker that is easily interpretable by practitioners.

Motivated by such considerations, in this paper we approach diagnostic accuracy under umbrella and tree ordering from a different perspective. Rather than extending ROC-type representations, we focus directly on measuring the degree of separation between the distribution of the biomarker in the healthy population and those corresponding to diseased subclasses. To this end, we introduce a new separation index, denoted by SIK, specifically designed for umbrella and tree ordering settings. The proposed index is closely related to the overlap coefficient, a classical measure quantifying the agreement between probability distributions \citep{schmid2006nonparametric,anderson2012nonparametric,franco2021inference}. In contrast to existing ROC-based summaries, the SIK provides a direct and naturally interpretable quantification of the overall overlap structure between healthy and diseased populations.

Beyond its intuitive interpretation, the proposed index also admits a probabilistic characterization and is naturally connected to a classification rule based on likelihood ratios. This connection provides additional insights into the statistical meaning of the measure and its relationship with discrimination accuracy. We further develop inferential procedures for the proposed index in both parametric and nonparametric settings, including point and interval estimation methods. The finite-sample performance of the proposed procedures is investigated through an extensive simulation study.

Finally, we illustrate the practical usefulness of the proposed methodology through the analysis of publicly available single-cell transcriptomic data from the Allen Brain Atlas, highlighting the relevance of the proposed framework in a modern neurobiological application characterized by substantial cellular heterogeneity.

The remainder of the paper is organized as follows. Section~2 introduces the proposed index and discusses its main properties. Parametric and nonparametric inferential procedures are developed in Section~3, with theoretical results collected in the appendices. Simulation results are presented in Section~4. Section~5 contains the real-data application, and concluding remarks are provided in Section~6.

\section{The proposed separation index}
\subsection{Definition and some properties}
\label{s1}
The separation index we propose is defined as 
\begin{equation}
\SIK = 1 - \int_{-\infty}^{+\infty} \min\left\{f_1(y), \max_{2 \le k \le K}  f_k(y) \right\} \, \ud y,
\label{eq:SIK}
\end{equation}
where $f_1(\cdot),f_2(\cdot),\ldots,f_K(\cdot)$ denote the density functions of $Y_1,Y_2,\ldots,Y_K$, respectively. By its definition, the SIK values range from 0 to 1, reaching 1 in the case of complete separation. Taking into account the discussion in \citet{franco2021inference}, where a similarity index based on an overlapping area between two distributions is proposed, we suggest the following rough guideline for measuring the level of separation (and therefore the accuracy of a marker) in the setting considered here:
\[
\left\{
\begin{array}{ll}
\mathrm{SIK} = 0 & \rm{no} \\
0<\mathrm{SIK} \le 0.25 & \rm{poor} \\
0.25<\mathrm{SIK} \le 0.45 & \rm{good} \\
0.45<\mathrm{SIK} \le 0.65 & \rm{very}\, \rm{good} \\
\mathrm{SIK} >0.65 & \rm{excellent}
\end{array}
\right.
\]
A nice property of the SIK index is that it is invariant with respect to the assumed ordering, umbrella or tree. Moreover, it is easy to show that, under simple regularity conditions, the SIK is also invariant with respect to strictly increasing transformations (the proof, which follows the steps in \citet{schmid2006nonparametric}, is provided in Appendix A). This means that, if we consider a strictly increasing and differentiable transformation $\delta(\cdot)$, then
\[
\SIK = \SIK(Y_1;\ Y_2,\dots,Y_K)= \SIK(\delta(Y_1);\ \delta(Y_2),\dots,\delta(Y_K))= \ \SIK_\delta.
\]
Finally, by rearranging equation (\ref{eq:SIK}), the SIK can be expressed as an expected value. In fact, we can write:
\begin{eqnarray}
1 - \SIK &=& \int_{-\infty}^{+\infty} \min\left\{f_1(y), \max_{2 \le k \le K} f_k(y) \right\} \, \ud y \nonumber \\
&=& \int_{-\infty}^{+\infty} \frac{f_1(y)}{f_1(y)}\min\left\{f_1(y), \max_{2 \le k \le K}  f_k(y) \right\} \, \ud y \nonumber\\
&=& \int_{-\infty}^{+\infty} f_1(y)\min\left\{1, \max_{2 \le k \le K}  \frac{f_k(y)}{f_1(y)} \right\} \, \ud y \nonumber\\
&=& \E_{Y_1}\left[\min\left\{1, \max_{2 \le k \le K}  \frac{f_k(Y)}{f_1(Y)}\right\}\right], \label{SIK:average}
\end{eqnarray}
provided that  $f_1(\cdot)>0$.

\subsection{Probabilistic interpretation and related classification rule}

Let
$$
\Omega_1=\left\{y\in\mathcal R:\ f_1(y)>f_k(y),\ \forall k=2,\ldots,K\right\}
$$
denote the region where the density of the healthy population dominates all competing densities, and let \(\overline{\Omega}_1\) denote its complement, i.e. the region where
$
f_1(y)\le f_k(y)
$
for at least one \(k=2,\ldots,K\).

Define
$$
u(y)=\max_{2\le k\le K}\frac{f_k(y)}{f_1(y)}.
$$
Notice that \(u(y)<1\) for \(y\in\Omega_1\), whereas \(u(y)\ge1\) for \(y\in\overline{\Omega}_1\).
On writing
$$
1-\SIK=\E_{Y_1}\!\left[\min\{1,u(Y)\}\right],
$$
it is easy to see that
$$
1-\SIK=\int_{\Omega_1}u(y)f_1(y)\,dy+\int_{\overline{\Omega}_1}f_1(y)\,dy,
$$
that is,
\begin{equation}
1-\SIK=\E_{Y_1}\!\left[u(Y)\,\I(Y\in\Omega_1)\right]+P_{Y_1}(\overline{\Omega}_1),
\label{Siksum}
\end{equation}
where $\I(\cdot)$ denotes the indicator function. The term
$$
P_{Y_1}(\overline{\Omega}_1)
$$
admits an immediate probabilistic interpretation: it is the probability that an observation from the healthy population falls in a region where at least one competing density exceeds \(f_1(y)\). Hence, under the likelihood-based classification rule\\

{\it R1: ``classify a subject as healthy if the test value \(y\) satisfies \(f_1(y) > f_k(y)\) for all \(k = 2,3,\ldots,K\)''},\\

\noindent
this quantity corresponds to the probability of misclassifying a healthy subject. 

 It remains to clarify the interpretation of the quantity  $$\E_{Y_1}\!\left[u(Y)\,\I(Y\in\Omega_1)\right]$$ in expression (\ref{Siksum}). To this end, we distinguish between two settings: binary and multi-class classification problems.

\begin{itemize}
\item[(a)]  In a binary classification problem, we have:
\begin{eqnarray}
\E_{Y_1}\left( \frac{f_2(Y)}{f_1(Y)} \I(Y \in \Omega_1)\right) &=& \int_{\Omega_1} f_2(y) \ud y \nonumber\\
&=& 1 - \int_{\overline{\Omega}_1} f_2(y) \ud y \nonumber \\
&=& 1 - P_{Y_2}(\overline{\Omega}_1) \nonumber
\end{eqnarray}
where $P_{Y_2}(\overline{\Omega}_1)$ is the probability of correct classification for a subject from $Y_2$, using  rule {\it R1}. 
Hence, under this rule, $P_{Y_1}(\Omega_1)$ represents the specificity, while $P_{Y_2}(\overline{\Omega}_1)$ corresponds to the sensitivity. In this scenario, the $\SIK$ turns out to be 1 minus the sum of the probabilities of incorrect classification, expressed mathematically as 
\begin{equation}
\SIK = 1 - [P_{Y_1}(\overline{\Omega}_1)+ P_{Y_2}(\Omega_1)],
\label{SIK:P1}
\end{equation}
which can also be rewritten as 
\begin{equation}	
\SIK = P_{Y_1}(\Omega_1)+ P_{Y_2}(\overline{\Omega}_1)-1.
\label{SIK:J1}
\end{equation}
Equation (\ref{SIK:J1}) makes it evident that, in the binary case, the SIK coincides with the Youden index, denoted as $J^*$, for the rule $R1$. 

Notably, $J^*$ equals the optimal value of the Youden index, say $J$, derived from the classical ROC curve for the marker, assuming a monotonic stochastic ordering $Y_1<Y_2$ and that the two densities, $f_1$ and $f_2$, intersect at a single point. This finding is consistent with the conclusions established in \citet{samawi2017notes}. 	

However, in general, $J^*\ne J$, as shown by the example depicted in Figure \ref{fig1}. In this example, $Y_1\sim \mathcal{N}(-5, 4)$, $Y_2$ has a distribution that is a mixture, i.e., $Y_2\sim 0.5 \mathcal{N}(-5.75,1)+0.5 \mathcal{N}(-3, 3.24)$, and there are three points of intersection between $f_1$ and $f_2$. According to the Youden criterion, the optimal threshold is determined to be $c_0 = -2.882$, 
yielding a value of $J = 0.093$. 
Conversely, the value of the $\SIK = J^*$, is 0.149, indicating that $J^*$ exceeds $J$. This should not be surprising, since the classification rule for which $J^*$ is calculated is based on the ratio $f_2/f_1$, which represents a transformation of the test values that  
enjoys an optimal ROC curve (see, for example, \citealp{adimari2021non}).

\begin{figure}[htbp]
\begin{center}
\begin{tabular}{@{}c @{}c @{}c}
\includegraphics[width=0.35\textwidth]{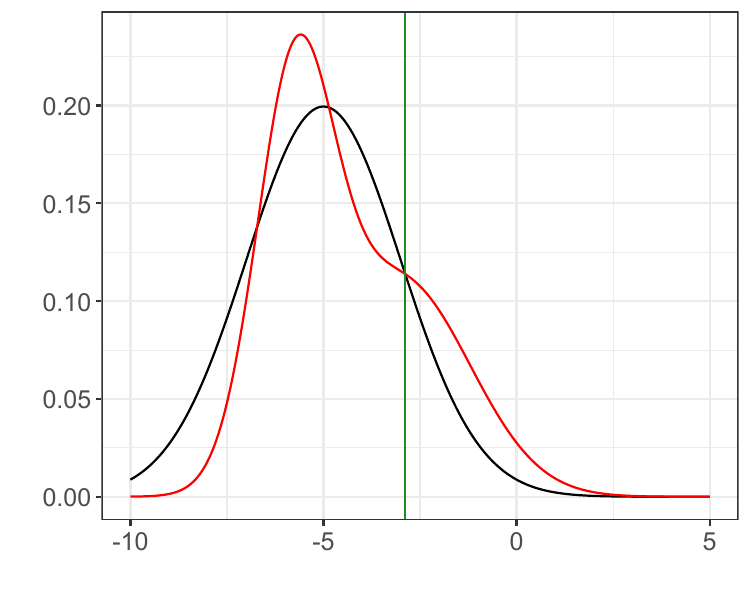} & \hspace{0.2cm} &
\includegraphics[width=0.35\textwidth]{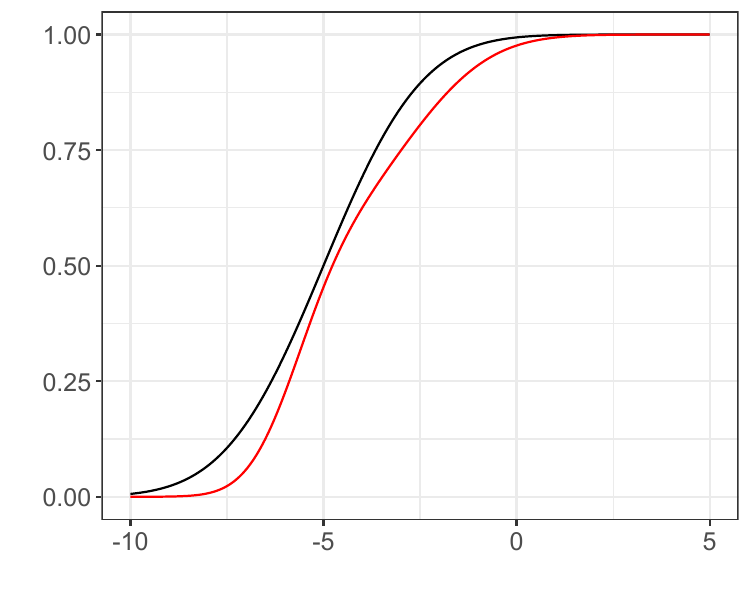} 
\end{tabular}
\caption{Two classes, with Normal (healthy) and mixture distributions under monotone ordering. Densities (left panel) and cumulative distribution functions. The vertical line is at the optimal threshold value -2.882, based on the Youden index.}
\label{fig1}
\end{center}
\end{figure}

\item[(b)] In a multi-class classification problem with $K \ge 3$, under the classification rule $R1$, $P_{Y_1}(\Omega_1)$ continues to represent the specificity.
Moreover, under rule {\it R1}, for each \(y\in\Omega_1\), \ $u(y)$ quantifies the strongest support in 
favor of a non-healthy classification, relative to the support provided by the healthy population, at \(y\). Consequently, the term
$
\E_{Y_1}\!\left[u(Y)\,\I(Y\in\Omega_1)\right],
$
appearing in (\ref{Siksum}),
provides a measure of the overall ``difficulty'' of correct healthy classifications within \(\Omega_1\). 
In formulas,
$$
\E_{Y_1}\!\left[u(Y) \I(Y\in\Omega_1)\right]
=
\int_{\Omega_1}u(y)f_1(y)\,dy
\ge
\max_{2\le k\le K}\int_{\Omega_1}f_k(y)\,dy
=
\max_{2\le k\le K} P_{Y_k}(\Omega_1),
$$
where $P_{Y_k}(\Omega_1)$ represents the probability of misclassifying as healthy an observation from $Y_k,\,\,k=2,\ldots, K.$  This implies, from (\ref{Siksum}), that
$$
1 - \SIK \ge P_{Y_1}(\overline{\Omega}_1)+\max_{k=2,\ldots K} P_{Y_k}(\Omega_1).
$$
Hence, \(1-\SIK\) is bounded below by the sum of the actual risk of misclassifying healthy subjects and a quantity reflecting how strongly the most competitive non-healthy population supports observations classified as healthy. From this perspective,  \(1-\SIK\) is directly connected to the probability of misclassifying subjects from the healthy population under the likelihood-based classification rule, since it explicitly contains the probability that a healthy subject is incorrectly classified. 
It also accounts for the extent to which non-healthy populations support observations lying in the region assigned to 
the healthy population. 
Of course, this happens because \(1-\SIK\) intrinsically  measures
the degree of overlap between the healthy distribution and the competing distributions, with larger values corresponding to a greater overlap among the underlying densities. 

The previous expression can clearly be written analogously to (\ref{SIK:P1}), i.e., 
\begin{equation}
\SIK \le 1-[P_{Y_1}(\overline{\Omega}_1)+\max_{k=2,\ldots K} P_{Y_k}(\Omega_1)].
\label{SIK:P2}
\end{equation}

Furthermore, in alignment with (\ref{SIK:J1}), we also have 
\begin{equation}
\SIK \le P_{Y_1}(\Omega_1)+ [1-\max_{k=2,\ldots K} P_{Y_k}(\Omega_1)]-1 = P_{Y_1}(\Omega_1)+ \min_{k=2,\ldots K} P_{Y_k}(\overline{\Omega}_1)-1 .
\label{SIK:J2}
\end{equation}
Here, the quantity $\min_{k=2,\ldots K} P_{Y_k}(\overline{\Omega}_1),$  denotes the smallest sensitivity value across the different disease classes.  Notice that the probability $P_{Y_k}(\overline{\Omega}_1)$ is class-specific,  that is, it depends on the distribution of the test $Y_k$ on $\Omega_1$. 

Considering the interpretation of the right-hand side of (\ref{SIK:J2}), namely,
\[
P_{Y_1}(\Omega_1)+ \min_{k=2,\ldots K} P_{Y_k}(\overline{\Omega}_1)-1,
\]
it becomes evident that this serves as a natural extension of the Youden index, $J_K^*$ say, to cases involving umbrella or tree ordering, under the classification rule $R1$ discussed herein, based on likelihood ratios. Therefore, from (\ref{SIK:J2}), it follows that the SIK represents a lower bound also for $J_K^*$.

\end{itemize}
Let us conclude this section with one final consideration.
 Relations (\ref{SIK:P2}) and (\ref{SIK:J2}) also hold when umbrella and tree ordering assumptions are simultaneously necessary, that is, when 
one must assume that $(Y_1,\ldots,Y_{j-1})<Y_j<(Y_{j+1},\ldots,Y_K)$, if $Y_j$ 
denotes the variable representing the test values in the class of healthy subjects.
In this case, the SIK still measures the level of separation between the healthy population and the two subgroups of diseased subjects. Furthermore, the classification rule $R1$, based on likelihood ratios with threshold 1, continues to be adequate and effective. Referring to this rule, the SIK still can be interpreted as a lower bound for the quantity 1 minus the maximum probability of incorrect classification (and for the corresponding Youden index). Figure \ref{fig6} illustrates an example, with five disease classes.

\begin{figure}[htbp]
\begin{center}
\begin{tabular}{@{}c @{}c @{}c}
\includegraphics[width=0.35\textwidth]{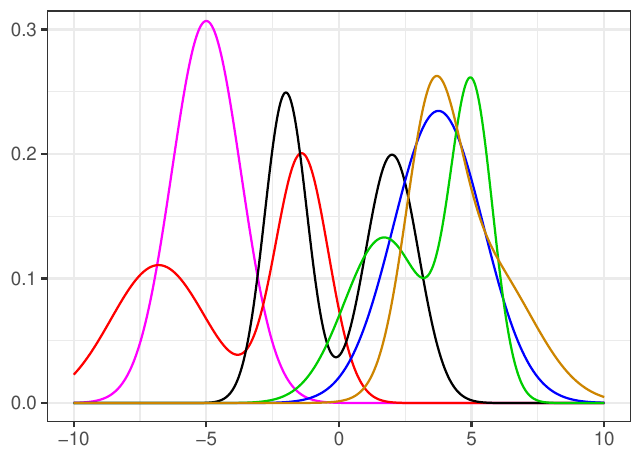} & \hspace{0.2cm} &
\includegraphics[width=0.35\textwidth]{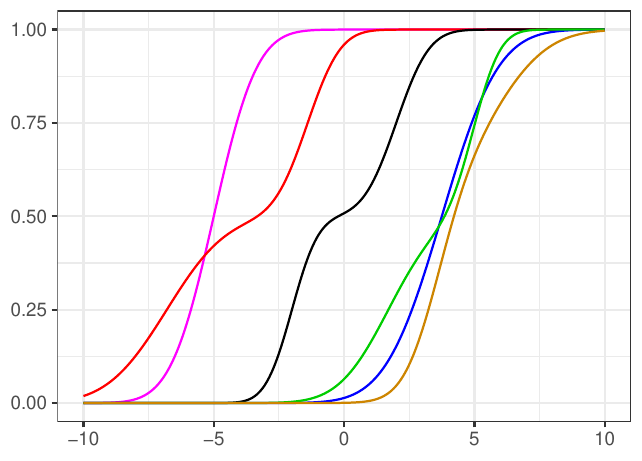} 
\end{tabular}
\caption{
Six classes. Densities (left panel) and cumulative distribution functions. Simultaneous umbrella and tree orderings. In black, the distribution for the healthy subjects ($Y_3$). $Y_1\sim \mathcal{N}(-5,1.3^2)$, $Y_2\sim 0.5\mathcal{N}(-6.8, 1.8^2)+0.5\mathcal{N}(-1.4,1)$, $Y_3\sim 0.5\mathcal{N}(-2, 0.8^2)+0.5\mathcal{N}(2,1)$, $Y_4\sim \mathcal{N}(3.75,1.7^2)$, $Y_5\sim 0.5 \mathcal{N}(1.7,1.5^2)+0.5 \mathcal{N}(5, 0.8^2)$ and $Y_6\sim 0.5 \mathcal{N}(5.5, 1.8^2)+0.5 \mathcal{N}(3.5, 1)$. The classification rule based on the likelihood ratios with a threshold of 1 can still be effective.	
}
\label{fig6}
\end{center}
\end{figure}

\section{Inference}
From the discussion in the previous section, it emerges that, at least in principle, the separation index we propose can be used to evaluate the discriminatory ability of markers or diagnostic tests under tree (or umbrella) ordering. 
In fact, the SIK measures, in a natural way,  the degree of separation among distributions 
and could be used in conjunction with the classification rule {\it R1}, based on likelihood ratios, to which it is related. 
Moreover, it also serves to cover situations where both the umbrella and tree ordering must be simultaneously considered.

In practical applications, however, the researcher relies solely on the available data to extract insights regarding the phenomenon under investigation. Consequently, from an applied perspective, it is essential to perform accurate and reliable inference on the SIK to enable its effective and meaningful utilization. To achieve this objective, this section presents a discussion on various inferential methodologies designed to address problems related to point estimation and interval estimation, applicable in both parametric and non-parametric frameworks.

\subsection{Parametric inference}
\label{sec:est}
Let $\left\{Y_{k1}, \ldots, Y_{kn_k}\right\}$ be a i.i.d random sample from $Y_k$, the test result for $n_k$ patients from the $k$-th class, $k = 1, 2, \ldots, K$. If we assume that $Y_1, Y_2,\ldots,Y_K$
belong to fixed parametric families, the densities  $f_1,f_2,\ldots,f_K$ will be known in their shape and will depend on finite-dimensional parameters, say $\theta_1,\theta_2,\ldots,\theta_K$, i.e., it will be $f_k(y)=f_k(y;\theta_k)$, for $k=1,2,\ldots,K.$
Based on the observations, the unknown parameters can be estimated by the maximum likelihood method, i.e., by maximizing the log-likelihood function
$$
l(\theta_1,\theta_2,\ldots,\theta_K)=\sum_{i=1}^{n_1}\log [f_1(Y_{1i};\theta_1)]+\sum_{i=1}^{n_2}\log[f_2(Y_{2i};\theta_2)]+\cdots+\sum_{i=1}^{n_K}\log[f_K(Y_{Ki};\theta_K)]. 
$$
Given the independence of the samples, it follows that
$$
\widehat{\theta}_k=\arg \max_{\theta_k} \left\{ \sum_{i=1}^{n_k}\log[f_k(Y_{ki};\theta_k)]  \right\},
$$
$k=1,2,\ldots,K$.

It is well known that, under standard regularity conditions, maximum likelihood estimators are consistent and asymptotically normal. Since the densities $f_1,f_2,\ldots,f_K$ are continuous functions of 
$\theta_1,\theta_2,\ldots, \theta_K$, respectively, a consistent estimator for the SIK can be obtained by using the plug-in method:
\begin{equation}
\widehat{\mathrm{SIK}} = 1 - \int_{-\infty}^{+\infty} \min\left\{f_1(y;\widehat{\theta}_1), \max_{2 \le k \le K} f_k(y;\widehat{\theta}_k) \right\} \, \ud y,
\nonumber
\label{eq:SIK_para}
\end{equation}
where the integral must, in general, be computed numerically.

In order to avoid integration in the SIK estimation, an alternative approach follows from equation (\ref{SIK:average}). 
In fact, since $$\SIK=1-\E_{Y_1}\left[\min\left\{1, \max_{2 \le k \le K}  \frac{f_k(Y)}{f_1(Y)}\right\}\right],$$ using the plug-in method again, we can obtain the point estimate as
\begin{equation}
\widehat{\mathrm{SIK}}_A = 1-\frac{1}{n_1}\sum_{i=1}^{n_1}
\min\left\{1, \max_{2 \le k \le K} \frac{f_k(Y_{1i};\widehat{\theta}_k)}{f_1(Y_{1i};\widehat{\theta}_1)} \right\}.
\label{eq:SIK_est_ave}
\end{equation}
In Appendix B, we show that, under suitable conditions, the estimator $\widehat{\mathrm{SIK}}_A$ is consistent and asymptotically normal.
An estimate of the variance, 
$\widehat{\mathrm{var}}(\widehat{\mathrm{SIK}}_A)$, 
can be obtained as a function of the estimated Fisher information matrices (see equations (\ref{eq:var_P_est}) and (\ref{eq:var_P_est_2}) in Appendix B), or by a simple block bootstrap procedure.
Therefore, confidence intervals of nominal level $1-\alpha$ are built as $\widehat{\mathrm{SIK}}_A\pm z_{1-\alpha/2}\sqrt{\widehat{\mathrm{var}}(\widehat{\mathrm{SIK}}_A)}$, where $z_{1-\alpha/2}$ is the suitable quantile of the standard normal distribution.

As a special example, we consider below the normal case.
Assume that $Y_k \sim \mathcal{N}(\mu_k, \sigma^2_k)$, \ $k = 1, 2, \ldots, K$. 
Then,  equation (\ref{eq:SIK}) can be expressed as 
\begin{equation}
\mathrm{SIK} = 1 - \int_{-\infty}^{+\infty} \min\left\{\phi(y), \max_{2 \le k \le K} \frac{\sigma_1}{\sigma_k} \phi\left(\frac{\sigma_1}{\sigma_k} y + \frac{\mu_1 - \mu_k}{\sigma_k}\right) \right\} \, \ud y,
\label{eq:SIK_normal}
\nonumber
\end{equation}
where $\phi(\cdot)$ denotes the density function of a standard normal distribution. 
Let $\widehat{\mu}_k$ and $\widehat{\sigma}_k$ be the maximum likelihood estimates of $\mu_k$ and $\sigma_k$, respectively. Then, from (\ref{eq:SIK_est_ave}), the estimate of SIK 
under normality is straightforwardly obtained as
\begin{equation}
\widehat{\mathrm{SIK}}_A = 1-\frac{1}{n_1}\sum_{i=1}^{n_1}
\min\left\{1, \max_{2 \le k \le K}
\frac{\widehat{\sigma}_1 \phi\left(\frac{\widehat{\sigma}_1}{\widehat{\sigma}_k} Y_{1i} + \frac{\widehat{\mu}_1 - \widehat{\mu}_k}{\widehat{\sigma}_k}\right)}
{\widehat{\sigma}_k\phi(Y_{1i})} \right\}.
\label{eq:SIK_normal_est_ave}
\end{equation}

\subsection{Non-parametric inference}
In a non-parametric setting, the density functions $f_k(\cdot)$, $k=1,2,\ldots,K$, can be estimated by using the simple histogram estimator \citep{freedman1981histogram}, i.e.,
\[
\widehat{f}_k(y) = \frac{1}{n_k h_k}\sum_{i = 1}^{n_k}\I\left(\frac{|Y_{ki} - y|}{h_k} \le \frac{1}{2}\right),
\]
where $h_k$ is a bandwidth, set equal to $h_k = 2\mathrm{IQR}_k n_k^{-1/3}$, with $\mathrm{IQR}_k$ that denotes the empirical interquartile range for $Y_k$. Then, the histogram-based estimate of the SIK is obtained by placing histogram estimates $\widehat{f}_k(\cdot)$ into (\ref{eq:SIK_est_ave}),
\begin{equation}
\widehat{\mathrm{SIK}}_A = 
1 - \frac{1}{n_1} \sum_{i=1}^{n_1} 
\min\!\left\{ 1, \max_{2 \leq k \leq K} 
\frac{\hat f_k(Y_{1i})}{\hat f_1(Y_{1i})} \right\}.
\label{eq:SIK_emp}
\end{equation}
In Appendix C, we investigate the asymptotic behaviour of the estimator and show that, under suitable conditions, it is consistent and asymptotically normal. The conditions we consider are probably stronger than what is actually necessary. In fact, we believe that the asymptotic normality of $\widehat{\mathrm{SIK}}_A$ continues to hold under weaker conditions, and thus in a broader range of contexts. This conjecture is supported by the results of our simulation study described in the next section.

A standard block bootstrap procedure can be used to obtain the estimated variance of $\widehat{\mathrm{SIK}}_A$:
\begin{enumerate}
\item given the observed data $Y_{k1},\ldots,Y_{kn_k}$,  $k=1,2\ldots K$, obtain the estimates $\hat f_1,\hat f_2,\ldots, \hat f_k$ and $\widehat{\mathrm{SIK}}_A$;
\item get $B$  bootstrap samples $\{Y_1\}_b, \{Y_2\}_b,\ldots,\{Y_K\}_b$, for $b = 1,\ldots,B$, of sizes $n_1,n_2,\ldots, n_K$, respectively;
\item from the $b$-th K-tuple of bootstrap samples, compute the estimates $\hat f_{1b},\hat f_{2b},\ldots, \hat f_{kb}$ and then $\widehat{\mathrm{SIK}}_{Ab}$;
\item get the estimate $\widehat{\mathrm{var}}(\widehat{\mathrm{SIK}}_A)$ as the sample variance from the values $\widehat{\mathrm{SIK}}_{Ab}$, $b=1,\ldots, B$.
\end{enumerate}
Approximate confidence intervals of nominal level $1-\alpha$ are built as $\widehat{\mathrm{SIK}}_A\pm z_{1-\alpha/2}\sqrt{\widehat{\mathrm{var}}(\widehat{\mathrm{SIK}}_A)}$.

\section{Simulation study}
\label{sec:simu}
To investigate the finite-sample behaviour of the proposed inferential procedures,  
we conduct a Monte Carlo study. We consider five different scenarios, with four classes and tree ordering. The scenarios are listed in Table \ref{tab:scenarios}.  These choices cover a diverse set of data-generating mechanisms of increasing levels of complexity,  ranging from ideal parametric settings with normally distributed outcomes to departures from normality, including skewed, heavy-tailed, and heterogeneous distributions. In addition, mixture distributions are also examined to represent multimodal outcomes under heterogeneity. The true SIK varies to reflect different degrees of discrimination. 
Across all scenarios, both balanced and unbalanced sample sizes are considered, with sample sizes ($n_1,\ n_2,\ n_3,\ n_4$)  set at (25, 25, 25, 25), (50, 50, 50, 50), (50, 75, 75, 75), (75, 50, 50, 50), (100, 100, 100, 100). For each scenario, 5000 sets of four independent random samples are generated. For the bootstrap process, we fix $B=200$.

Simulation results are given in Tables \ref{tab:s1}-\ref{tab:s5}. Each table (except Table \ref{tab:s5} which only considers non-parametric approach) gives the mean of the MC estimates ($\widehat{\mathrm{SIK}}_A$) for both parametric (P) and non-parametric (NP) estimator; its relative bias multiplied by 100; the Monte Carlo standard deviation (SD-MC); the mean of standard deviations obtained through likelihood (SD-LL); the mean of bootstrap standard deviations (SD-B); the Monte Carlo coverage probability (CP) of $95\%$ confidence intervals based on the asymptotic normality and the variance estimated via the likelihood approach (LL) and via bootstrap (B).
We also provide the coverage probability of confidence intervals constructed by applying logit transformation (B$\xi$), i.e. by considering the parameter $\xi = \text{logit}(\SIK)$, both in parametric and nonparametric cases. 

In the normal scenarios (Scenarios 1 and 2), as shown in Table \ref{tab:s1}, the parametric estimator exhibits negative finite-sample bias that decreases as sample size increases, with smaller bias when the true SIK is larger. Monte Carlo standard deviations are closely matched by likelihood-based and bootstrap variance estimates. Coverage probabilities based on asymptotic normality are near the nominal level, while bootstrap confidence intervals constructed on the logit scale show coverage above the nominal level in small samples. The non-parametric estimator shows larger bias and higher variability in these settings.

Under departures from normality (Scenarios 3 - 5), as shown in Table \ref{tab:s3}, the parametric estimator maintains similar bias and variance patterns, with bias decreasing as sample size increases. Coverage remains near nominal across inference methods. Differences between parametric and non-parametric estimators are reduced under distributional heterogeneity. In the mixture setting (Scenario 6), the non-parametric estimator shows decreasing bias and variability with increasing sample size, and bootstrap-based confidence intervals achieve coverage near the nominal level, with higher coverage under logit transformation.

\begin{figure}[htbp]
\centering
\caption{Densities of $Y_1$ (black), $Y_2$ (red), $Y_3$ (green) and $Y_4$ (blue) for each scenario in the simulation study.}
\label{fig7}
\includegraphics[width=0.32\textwidth]{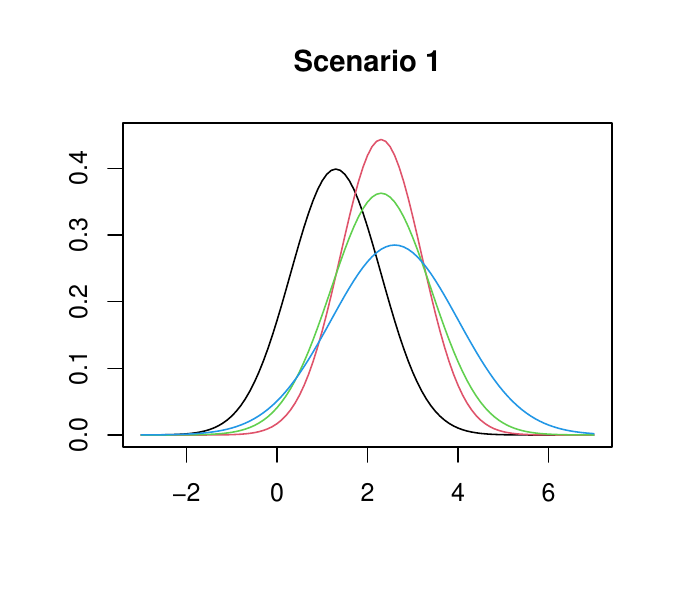}\hfill
\includegraphics[width=0.32\textwidth]{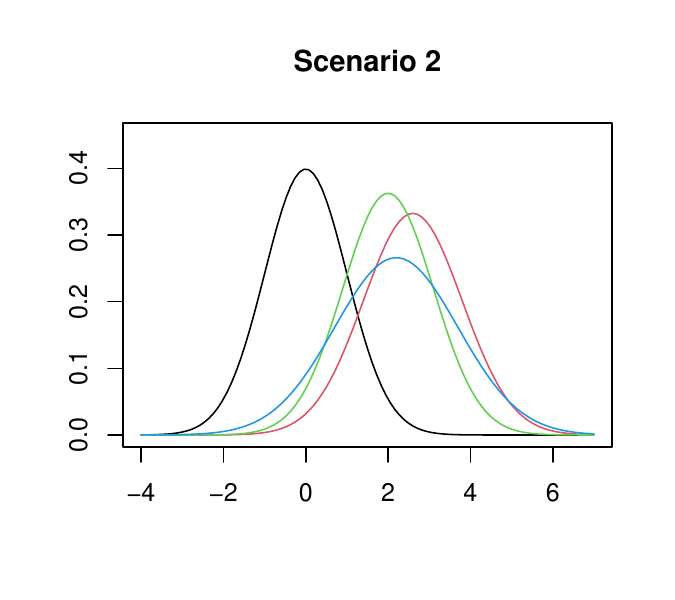}\hfill
\includegraphics[width=0.32\textwidth]{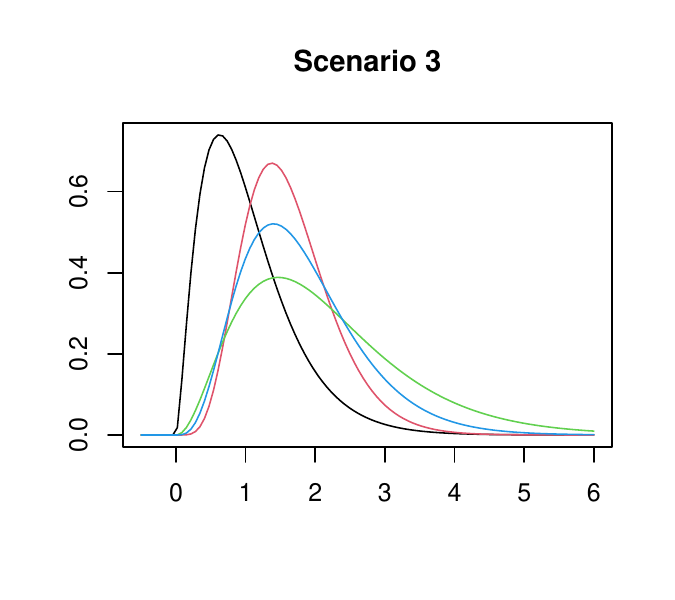}
\includegraphics[width=0.32\textwidth]{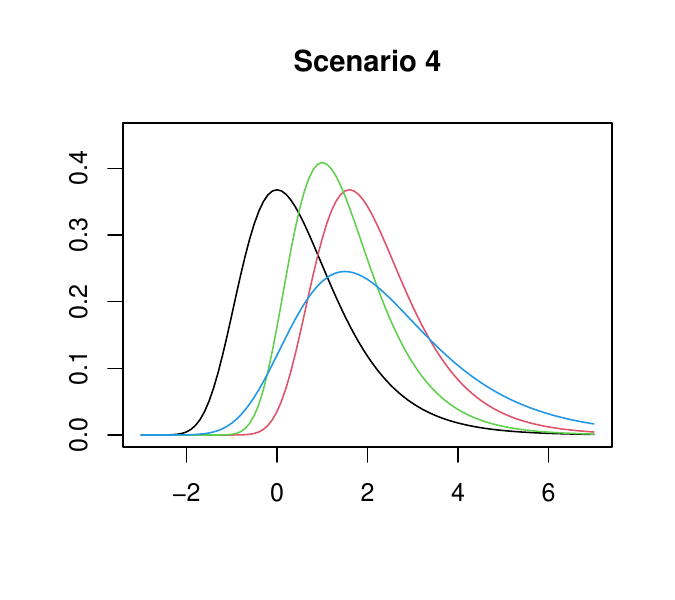}\hfill
\includegraphics[width=0.32\textwidth]{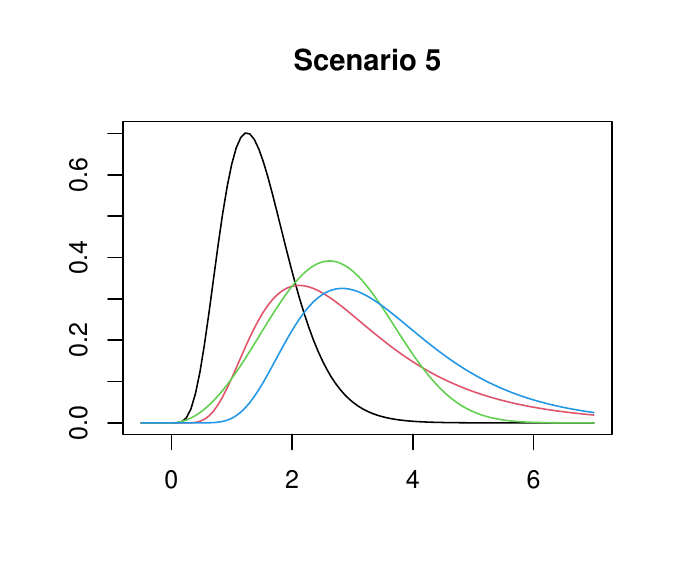}\hfill
\includegraphics[width=0.32\textwidth]{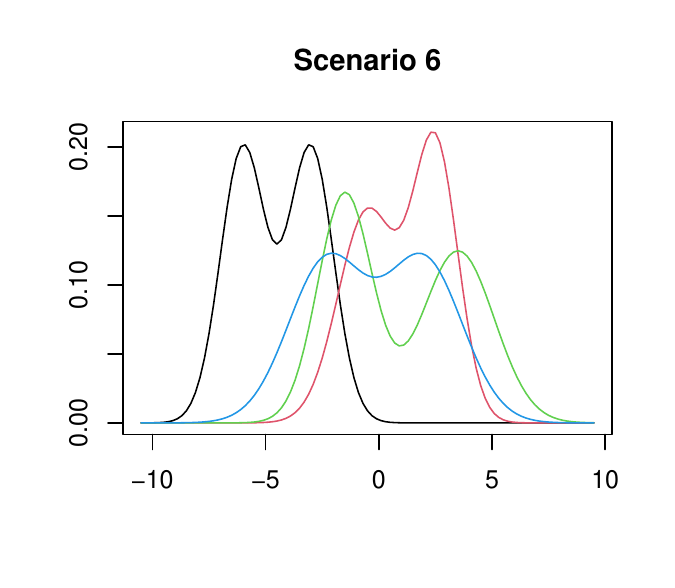}
\end{figure}

A final, but important, remark concerns the use of the reparameterization based on the logit function. The simulation results -more specifically those related to Scenarios 1 and 3- show that, for the non-parametric approach, it may be essential to resort to such reparameterization to obtain more accurate confidence intervals, even with medium-to-large sample sizes. As can be seen by looking at Figure \ref{fig7}, Scenarios 1 and 3 are characterized by test distributions that, within the disease classes, exhibit densities that are very close to each other around the crossing point. Our hypothesis is that, in such situations, the asymptotic normality of the estimator $\widehat{\mathrm{SIK}}_A$ is achieved slowly, and the logit transformation intervenes by improving the normal approximation itself.

\begin{table}[htpb]
\caption{Scenarios for the simulation study. Here, $\mathcal{N}$,
$\mathcal{LN}$, $\mathcal{G}$, $\mathcal{W}$ and $\mathcal{G}u$ indicate normal, log-normal, gamma, Weibull and Gumbel distributions. True values for SIK.}
\label{tab:scenarios}
\begin{small}
\begin{center}
\begin{tabular}{r r r r r r }
\hline
Scenario & $Y_1$ & $Y_2$ & $Y_3$ & $Y_4$  & SIK \\
\hline
1 & $\mathcal{N}(1.3, 1)$ & $\mathcal{N}(2.3, 0.9^2)$ & $\mathcal{N}(2.3, 1.1^2)$ & $\mathcal{N}(2.6, 1.4^2)$ & 0.339 \\[4pt]
2 & $\mathcal{N}(0, 1)$ & $\mathcal{N}(2.6, 1.2^2)$ & $\mathcal{N}(2, 1.1^2)$ & $\mathcal{N}(2.2, 1.5^2)$ & 0.617 \\[4pt]
3 & $\mathcal{G}(2.5,2.4)$ & $\mathcal{G}(6.5,4)$ & $\mathcal{G}(3.2,1.5)$& $\mathcal{G}(4.5,2.5)$& 0.375 \\[4pt]
4 & $\mathcal{G}u(0, 1)$ & $ \mathcal{G}u(1.6, 1) $ & $ \mathcal{G}u(1, 0.9)$ & $\mathcal{G}u( 1.5, 1.5)$ & 0.348 \\[4pt]
5 & $\mathcal{G}(6, 4)$ & $\mathcal{LN}(1, 0.5)$ & $\mathcal{W}(3, 3)$ & $\mathcal{LN}(1.2, 0.4)$ &  0.526 \\[4pt]
\multirow{2}{*}{6}  & $0.5\mathcal{N}(-6,1)+$ &
$0.5\mathcal{N}(-0.5,1.3^2)+$ & $0.5\mathcal{N}(-1.5,1.2^2)+$ &
$0.5\mathcal{N}(-2.3,1.7^2)+$ & \multirow{2}{*}{0.627}\\
& $0.5\mathcal{N}(-3,1)$ & $0.5\mathcal{N}(2.5,1)$& $0.5\mathcal{N}(3.5,1.6^2)$ & $0.5\mathcal{N}(2,1.7^2)$& \\[4pt]
\hline
\end{tabular}
\end{center}
\end{small}
\end{table}

\begin{table}[htbp]
\caption{Results for scenarios 1 and 2: Mean of the parametric (P) and non-parametric (NP) MC estimates ($\widehat{\mathrm{SIK}}_A$); relative bias; MC standard deviation (SD-MC); mean of standard deviations through likelihood (SD-LL); mean of bootstrap standard deviations (SD-B), MC coverage probability (CP) based on asymptotic normality with variance estimated via likelihood (LL) and via bootstrap (B) and on logit transformation (B$\xi$)}.
\label{tab:s1}
\centering
\begin{tabular}{@{\extracolsep{2pt}}rrcrcccccc@{}}
\hline
\multirow{2}{*}{Sample size} & & \multirow{2}{*}{$\widehat{\mathrm{SIK}}_A$} & \multirow{2}{*}{Bias} 
& \multicolumn{3}{c}{SD} 
& \multicolumn{3}{c}{CP}\\
\cline{5-7} \cline{8-10}
& & & & MC & LL & B & LL & B & B$\xi$ \\
\hline
\multicolumn{10}{l}{Scenario 1: True SIK: 0.339.} \\
\multirow{2}{*}{(25, 25, 25, 25)} 
& P & 0.313 & $-$7.680 & 0.096 & 0.104 & 0.097 & 0.953 & 0.925 & 0.982 \\ 
& NP & 0.290 & $-$14.270 & 0.099 &  & 0.103 &  & 0.911 & 0.976 \\[4pt]
\multirow{2}{*}{(50, 50, 50, 50)} 
& P & 0.322 & $-$4.929 & 0.069 & 0.073 & 0.070 & 0.953 & 0.941 & 0.981 \\ 
& NP & 0.296 & $-$12.670 & 0.073 &  & 0.074 &  & 0.892 & 0.953 \\ [4pt]
\multirow{2}{*}{(50, 75, 75, 75)} 
& P & 0.328 & $-$3.158 & 0.066 & 0.068 & 0.066 & 0.951 & 0.938 & 0.974 \\ 
& NP & 0.305 & $-$10.038 & 0.071 &  & 0.071 &  & 0.907 & 0.954 \\[4pt]
\multirow{2}{*}{(75, 50, 50, 50)} 
& P & 0.319 & $-$5.887 & 0.061 & 0.065 & 0.062 & 0.955 & 0.941 & 0.980 \\ 
& NP & 0.290 & $-$14.540 & 0.064 &  & 0.065 &  & 0.865 & 0.944 \\[4pt] 
\multirow{2}{*}{(100, 100, 100, 100)} 
& P & 0.329 & $-$2.786 & 0.049 & 0.051 & 0.050 & 0.950 & 0.942 & 0.964 \\ 
& NP & 0.304 & $-$10.135 & 0.054 &  & 0.054 &  & 0.895 & 0.942 \\ 
\hline
\multicolumn{10}{l}{Scenario 2: True SIK: 0.617.} \\
\multirow{2}{*}{(25, 25, 25, 25)} 
& P & 0.602 & $-$2.491 & 0.084 & 0.090 & 0.085 & 0.959 & 0.946 & 0.965 \\ 
& NP & 0.576 & $-$6.767 & 0.090 &  & 0.096 &  & 0.946 & 0.966 \\[4pt] 
\multirow{2}{*}{(50, 50, 50, 50)} 
& P & 0.610 & $-$1.275 & 0.060 & 0.063 & 0.060 & 0.955 & 0.945 & 0.957 \\ 
& NP & 0.587 & $-$4.887 & 0.065 &  & 0.068 &  & 0.938 & 0.945 \\[4pt]
\multirow{2}{*}{(50, 75, 75, 75)} 
& P & 0.613 & $-$0.718 & 0.057 & 0.057 & 0.056 & 0.950 & 0.942 & 0.953 \\ 
& NP & 0.595 & $-$3.682 & 0.061 &  & 0.063 &  & 0.947 & 0.954 \\[4pt]
\multirow{2}{*}{(75, 50, 50, 50)} 
& P & 0.609 & $-$1.442 & 0.054 & 0.057 & 0.055 & 0.958 & 0.949 & 0.956 \\ 
& NP & 0.586 & $-$5.166 & 0.059 &  & 0.061 &  & 0.939 & 0.942 \\[4pt]
\multirow{2}{*}{(100, 100, 100, 100)} 
& P & 0.614 & $-$0.546 & 0.043 & 0.044 & 0.043 & 0.949 & 0.945 & 0.950 \\ 
& NP & 0.598 & $-$3.158 & 0.047 &  & 0.048 &  & 0.943 & 0.944 \\ 			
\hline
\end{tabular}
\end{table}

\begin{table}[htbp]
\caption{ Results for scenarios 3 - 5: Mean of the parametric (P) and non-parametric (NP) MC estimates ($\widehat{\mathrm{SIK}}_A$); relative bias; MC standard deviation (SD-MC); mean of standard deviations through likelihood (SD-LL); mean of bootstrap standard deviations (SD-B), MC coverage probability (CP) based on asymptotic normality with variance estimated via likelihood (LL) and via bootstrap (B) and on logit transformation (B$\xi$).}
\label{tab:s3}
\begin{tabular}{@{\extracolsep{2pt}}rrcrcccccc@{}}
\hline
\multirow{2}{*}{Sample size} & & \multirow{2}{*}{$\widehat{\mathrm{SIK}}_A$} & \multirow{2}{*}{Bias} 
& \multicolumn{3}{c}{SD} 
& \multicolumn{3}{c}{CP} \\
\cline{5-7} \cline{8-10}
& & & & MC & LL & B & LL & B & B$\xi$ \\
\hline
\multicolumn{10}{l}{Scenario 3: True SIK: 0.375.} \\
\multirow{2}{*}{(25, 25, 25, 25)} 
& P & 0.355 & $-$5.500 & 0.099 & 0.105 & 0.099 & 0.952 & 0.934 & 0.985 \\ 
& NP & 0.336 & $-$10.456 & 0.103 &  & 0.107 &  & 0.918 & 0.980 \\[4pt]
\multirow{2}{*}{(50, 50, 50, 50)} 
& P & 0.362 & $-$3.518 & 0.069 & 0.073 & 0.071 & 0.957 & 0.947 & 0.979 \\ 
& NP & 0.346 & $-$7.933 & 0.074 &  & 0.076 &  & 0.925 & 0.964 \\[4pt]
\multirow{2}{*}{(50, 75, 75, 75)} 
& P & 0.365 & $-$2.839 & 0.066 & 0.068 & 0.067 & 0.954 & 0.949 & 0.978 \\ 
& NP & 0.350 & $-$6.680 & 0.072 &  & 0.073 &  & 0.928 & 0.963 \\[4pt] 
\multirow{2}{*}{(75, 50, 50, 50)} 
& P & 0.361 & $-$3.848 & 0.060 & 0.064 & 0.062 & 0.956 & 0.949 & 0.980 \\ 
& NP & 0.344 & $-$8.381 & 0.066 &  & 0.066 &  & 0.916 & 0.958 \\[4pt]
\multirow{2}{*}{(100, 100, 100, 100)} 
& P & 0.367 & $-$2.143 & 0.048 & 0.050 & 0.050 & 0.957 & 0.952 & 0.967 \\ 
& NP & 0.354 & $-$5.695 & 0.054 &  & 0.054 &  & 0.927 & 0.955 \\
\hline
\multicolumn{10}{l}{Scenario 4: True SIK: 0.348.} \\
\multirow{2}{*}{(25, 25, 25, 25)} 
& P & 0.350 & 0.691 & 0.102 & 0.106 & 0.101 & 0.949 & 0.932 & 0.967 \\ 
& NP  & 0.334 & $-$3.902 & 0.104 &  & 0.106 &  & 0.933 & 0.977 \\[4pt]
\multirow{2}{*}{(50, 50, 50, 50)} 
& P & 0.350 & 0.455 & 0.072 & 0.074 & 0.072 & 0.949 & 0.942 & 0.967 \\ 
& NP & 0.339 & $-$2.565 & 0.076 &  & 0.076 &  & 0.938 & 0.964 \\[4pt]
\multirow{2}{*}{(50, 75, 75, 75)} 
& P & 0.351 & 0.773 & 0.069 & 0.071 & 0.069 & 0.950 & 0.944 & 0.965 \\ 
& NP & 0.344 & $-$1.298 & 0.074 &  & 0.073 &  & 0.938 & 0.958 \\[4pt]
\multirow{2}{*}{(75, 50, 50, 50)} 
& P & 0.349 & 0.342 & 0.063 & 0.065 & 0.063 & 0.956 & 0.949 & 0.969 \\ 
& NP & 0.337 & $-$3.026 & 0.066 &  & 0.066 &  & 0.942 & 0.965 \\[4pt]
\multirow{2}{*}{(100, 100, 100, 100)} 
& P  & 0.349 & 0.189 & 0.051 & 0.052 & 0.052 & 0.951 & 0.947 & 0.959 \\ 
& NP & 0.343 & $-$1.307 & 0.056 &  & 0.055 &  & 0.940 & 0.956 \\
\hline
\multicolumn{10}{l}{Scenario 5: True SIK: 0.526.} \\
\multirow{2}{*}{(25, 25, 25, 25)} 
& P & 0.514 & $-$2.352 & 0.090 & 0.096 & 0.091 & 0.957 & 0.939 & 0.969 \\ 
& NP & 0.503 & $-$4.393 & 0.095 &  & 0.100 &  & 0.949 & 0.971 \\[4pt]
\multirow{2}{*}{(50, 50, 50, 50)} 
& P & 0.518 & $-$1.679 & 0.064 & 0.067 & 0.065 & 0.954 & 0.947 & 0.959 \\ 
& NP & 0.508 & $-$3.551 & 0.068 &  & 0.071 &  & 0.952 & 0.966 \\[4pt]
\multirow{2}{*}{(50, 75, 75, 75)} 
& P & 0.518 & $-$1.531 & 0.059 & 0.061 & 0.060 & 0.952 & 0.947 & 0.956 \\ 
& NP & 0.510 & $-$3.050 & 0.063 &  & 0.066 &  & 0.951 & 0.962 \\[4pt]
\multirow{2}{*}{(75, 50, 50, 50)} 
& P & 0.517 & $-$1.885 & 0.058 & 0.061 & 0.059 & 0.953 & 0.947 & 0.959 \\ 
& NP & 0.505 & $-$4.087 & 0.062 &  & 0.063 &  & 0.948 & 0.959 \\[4pt]
\multirow{2}{*}{(100, 100, 100, 100)} 
& P & 0.521 & $-$1.037 & 0.045 & 0.047 & 0.046 & 0.952 & 0.951 & 0.956 \\ 
& NP & 0.512 & $-$2.660 & 0.049 &  & 0.051 &  & 0.946 & 0.954 \\ 
\hline
\end{tabular}
\end{table}

\begin{table}[htbp]
\caption{Results for scenario 6: Mean of the non-parametric (NP) MC estimates ($\widehat{\mathrm{SIK}}_A$); relative bias; MC standard deviation (SD-MC); mean of bootstrap standard deviations (SD-B), MC coverage probability (CP) based on asymptotic normality with variance estimated via bootstrap (B) and on logit transformation (B$\xi$). True SIK: 0.627.}
\centering
\begin{tabular}{@{\extracolsep{2pt}}rcrcccc@{}}
\hline
\multirow{2}{*}{Sample size} & \multirow{2}{*}{$\widehat{\mathrm{SIK}}_A$} & \multirow{2}{*}{Bias} 
& \multicolumn{2}{c}{SD} 
& \multicolumn{2}{c}{CP} \\
\cline{4-5} \cline{6-7}
& & & MC  & B & B & B$\xi$ \\
\hline

(25, 25, 25, 25)
& 0.614 & $-$2.057 & 0.084 & 0.086 & 0.945 & 0.965 \\ 

(50, 50, 50, 50)
& 0.617 & $-$1.520 & 0.062 & 0.062 & 0.942 & 0.951 \\ 

(50, 75, 75, 75)
& 0.619 & $-$1.202 & 0.057 & 0.057 & 0.949 & 0.956 \\ 

(75, 50, 50, 50)
& 0.618 & $-$1.411 & 0.059 & 0.057 & 0.938 & 0.947 \\ 

(100, 100, 100, 100)
& 0.621 & $-$0.963 & 0.046 & 0.046 & 0.943 & 0.948 \\ 

\hline
\end{tabular}

\label{tab:s5}

\end{table}

\section{Quantifying separation in cortical neuronal classes}
\label{sec:apply}
The classification of neuronal cell types is a central focus in neuroscience research. Initially, morphological criteria served as the primary basis for defining cell types, later complemented by electrophysiological and neurochemical properties. Nowadays, single-cell transcriptomics has emerged as the preferred approach for cell type classification.

In the six-layered mouse cortex, excitatory neurons make up approximately 80–85\% of all neurons. These neurons are commonly classified according to cortical layer and projection target into major subclasses such as intratelencephalic (IT), extratelencephalic (ET), near-projecting (NP), and corticothalamic (CT) neurons, with further subdivision into transcriptionally distinct cell types.

In this application, we analyze publicly available single-cell transcriptomic data from the Allen Brain Atlas \citep{allenbrainatlas}.  We focus on glutamatergic (excitatory) neurons profiled in the anterior lateral motor cortex (ALM) of the mouse. Specifically, we consider five excitatory neuron subtypes that are sufficiently represented in the dataset, namely L2/3 intratelencephalic (IT), L5 IT, L5 pyramidal tract (PT), L6 corticothalamic (CT), and L6 IT neurons. Two additional glutamatergic subclasses available in the repository were excluded from the analysis due to the limited number of observed cells, which precluded reliable statistical inference.  

While current classification methods often associate molecular markers with specific neuronal subtypes, recent advances in single-cell transcriptomics indicate substantial continuous variation in gene expression across subtypes. Consequently, understanding the extent of overlap in marker expression across neuronal classes is an important problem for refining classification methodologies. Our analysis evaluates the ability of the molecular marker Lysosomal-associated membrane protein family member 5 (Lamp5) to discriminate among these neuronal subclasses. 

\begin{figure}[htbp]
\centering
\includegraphics[width=0.7\linewidth]{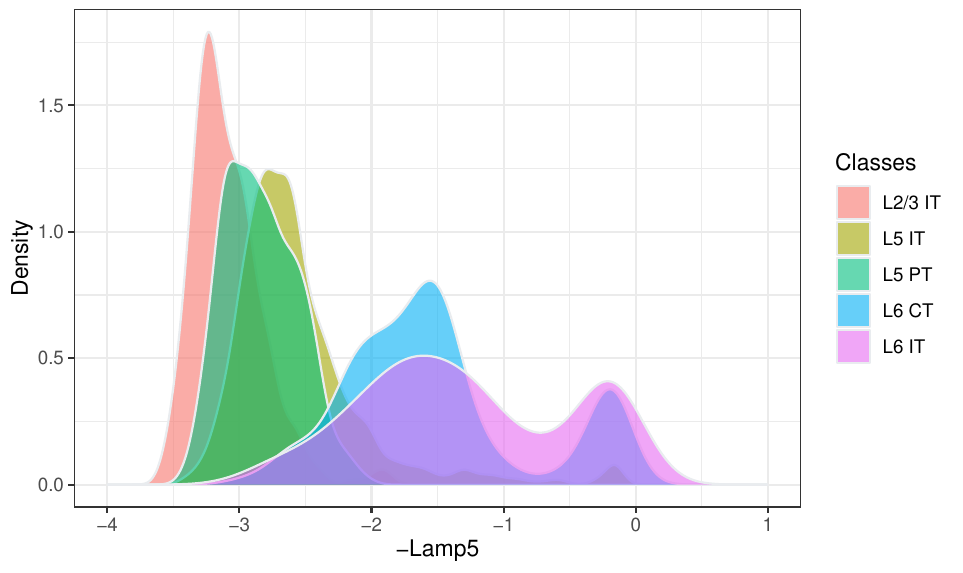}
\caption{Kernel density estimates of -Lamp5 expression levels in the five considered excitatory neuron subtypes.}
\label{fig:lamp5}
\end{figure}

The data are freely available online\footnote{{\tt https://celltypes.brain-map.org/rnaseq/mouse/v1-alm} $\,\,$ Data retrieval settings: all cells displayed; samples grouped by cluster, class, subclass, dissected region and dissected layer; both gene regions included; expression measured as CPM values with log$_{10}$ scaling.}. We take the most superficial layer, L2/3, as the reference category and focus on Lamp5 as the marker of interest. In the ALM cortex considered here, Lamp5 expression exhibits larger values in deeper-layer subtypes. For interpretability and consistency with earlier sections of the paper, we therefore reverse the sign of the marker in the analyses that follow. The final dataset contains expression values of Lamp5 from 3355 subjects: 325 for the L2/3 IT type, 2286 for the L5 IT type, 368 for the L5 PT type, 186 for the L6 CT type and 190 for the L6 IT type. Figure~\ref{fig:lamp5} displays the kernel-based distribution of the transformed marker for each considered subtype.
The plot is consistent with the tree ordering hypothesis, motivating the application of the proposed approach to estimate the separation index. The non-parametric estimate is 
$\widehat{\mathrm{SIK}}_A=0.367$, with a bootstrap-estimated standard error of 0.03.
By 
using the logit transformation, as outlined in Section \ref{sec:simu}, we obtain a non-parametric 
95\% confidence interval as $(0.314,\ 0.425)$.

The decomposition of $1-\widehat{\mathrm{SIK}}_A$ following (\ref{Siksum}) provides additional insights into the source of the incomplete separation. In the present application,
\(
1-\widehat{\mathrm{SIK}}_A=0.633,
\)
of which 0.351 is attributable to L2/3 IT cells falling outside \(\widehat{\Omega}_1\), that is, in regions where at least one competing subtype has an estimated density exceeding that of the reference population. The remaining component, equal to 0.282, reflects the residual competition arising from the other subtypes within \(\widehat{\Omega}_1\), where L2/3 IT remains the most likely class according to rule {\it R1}.

Therefore, the lack of complete separation is not explained solely by the presence of regions in which competing subtypes dominate the reference density. A substantial contribution also arises from regions where L2/3 IT is the most likely subtype, but its dominance over competing classes is relatively weak. This finding suggests that the overlap in Lamp5 expression across neuronal subclasses is driven by gradual transitions in expression patterns. Such a pattern is consistent with current evidence from single-cell transcriptomic studies indicating a continuous, rather than sharply segmented, organisation of cortical excitatory neuron identities.

\section{Conclusions}
\label{sec:disc}

This work has considered the problem of assessing separation among multiple disease classes using a continuous diagnostic marker in settings characterised by tree or umbrella ordering. A separation index, named SIK, was proposed as a complement to ROC-based methods, together with  a related classification rule, with the aim of providing a summary measure of class separation in this structured setting.

Estimation and interval estimation procedures for making inference on the SIK were considered under both parametric and non-parametric formulations, and their behaviour was investigated through theoretical arguments. A simulation study has provided an assessment of the finite-sample behaviour of the proposed inferential procedures across several distributional settings and sample size configurations. The results are broadly consistent with the theoretical properties of the procedures, indicating that the associated inference remains stable under various situations. The non-parametric estimator provides stable inference in settings where parametric modelling is less appropriate. Nevertheless, in the case of non-parametric inference, we strongly recommend the use of the logit transformation to obtain more reliable confidence intervals.

Although in the paper we focused on the case of tree ordering, the proposed methodologies are obviously also suitable under umbrella ordering and may even be useful when the assumptions of umbrella and tree ordering must be made simultaneously. This suggests potential applicability of the methods in a range of settings. A further step that we intend to address in future work concerns the inclusion of covariates in the analysis. In fact, in biomedical studies, it is common to collect not only diagnostic test results but also additional subject-specific information, such as age, sex, or comorbidity profiles. These covariates can impact the performance of the test and, consequently, the associated accuracy measures, such as the SIK.

\section*{Acknowledgement}
The European Union - Next Generation EU - PNRR ex D.M. 117/2023, jointly with Istituto Superiore di Sanit\`a (ISS) -CUP J33C23001470009- finances Gloria Remoli (GR). We thank E. Toschi (ISS) for facilitating GR's visit to the Faculty of Mathematics and Computer Science, University of Science, Vietnam National University Ho Chi Minh City, Vietnam.

\vspace*{1pc}

\noindent {\bf{Conflict of Interest}}
\noindent {\it{The authors have declared no conflict of interest.}}

\appendix
\numberwithin{equation}{section}

\section{Appendix}
\subsection{Appendix A}
In this section, we prove the invariance of SIK under strictly increasing and differentiable transformations. Let $\delta: \bcr \to \bcr$ be a strictly increasing and differentiable function. Under the transformation $X_k = \delta(Y_k)$, the density of $X_k$ is given by
\[
g_k(x) = \frac{f_k(\delta^{-1}(x))}{\delta'(\delta^{-1}(x))}
\]
for $k = 1, \ldots, K.$ Since $\delta$ is strictly increasing, we have $\delta'(y) > 0$, and the order among densities is preserved under the transformation. Then
\begin{eqnarray}
\mathrm{SIK}(X_1;\dots,X_K) 
&=& 1 - \int_{-\infty}^{+\infty} \min\left\{g_1(x), \max_{2 \le k \le K} g_k(x) \right\} \ud x \nonumber\\
&=& 1 - \int_{-\infty}^{+\infty} \min\left\{f_1(\delta^{-1}(x)), \max_{2 \le k \le K} f_k(\delta^{-1}(x)) \right\} \frac{1}{\delta'(\delta^{-1}(x))} \ud x. \nonumber
\end{eqnarray}
Applying the change of variable $x = \delta(y)$, so that $\mathrm{d}u = \delta'(y)\, \mathrm{d}y$, we get 
\[
\mathrm{SIK}(X_1;\dots,X_K) = 1 - \int_{-\infty}^{+\infty} \min\left\{f_1(y), \max_{2 \le k \le K} f_k(y) \right\} \, \mathrm{d}y = \mathrm{SIK}(Y_1;\dots,Y_K).
\]

\subsection{Appendix B}
In this section, we discuss the asymptotic behaviour of the estimator (\ref{eq:SIK_est_ave}). Consider the true $\mathrm{SIK}$ value  and its estimator expressed as 
\begin{eqnarray}
\SIK(Y_1;\btheta_0) = 1 - \E_{Y_1}\left[\min\left\{1, \max_{2 \le k \le K} \frac{f_k(Y_1; \theta_{0k})}{f_1(Y_1; \theta_{01})}\right\}\right] 
\nonumber
\end{eqnarray}
and
\[
\widehat{\mathrm{SIK}}_A(Y_1;\widehat{\btheta}) = 1 - \frac{1}{n_1} \sum_{i=1}^{n_1} \min\left\{1, \max_{2 \leq k \leq K} \frac{f_k(Y_{1i}; \widehat{\theta}_{k})}{f_1(Y_{1i}; \widehat{\theta}_{1})}\right\},
\]
respectively, where $\widehat{\btheta}=(\widehat{\theta}_1,\dots,\widehat{\theta}_K)^T$ are the maximum likelihood estimators for the parameters based on the respective samples. We want to show that the SIK estimator is asymptotically normal.

Assume that
\begin{enumerate}
\item Standard regularity conditions for the asymptotic normality of the maximum likelihood estimators hold. In particular, each density $f_k(y; \theta_k)$ is smooth in $\theta_k$ and the true parameter $\theta_{0k}$ lies in the interior of a compact parameter space.
\item The function
\[
v(y; \btheta) = \min\left\{1, \max_{2 \leq k \leq K} \frac{f_k(y; \theta_k)}{f_1(y; \theta_1)}\right\}
\]
is almost surely differentiable in $\btheta$ at the true parameter vector $\btheta_0$. This holds if the event that the inner maximum equals exactly 1, or there are ties among ratios, occurs with probability 0.
\item The second moments of the quantities involved satisfy
\[
\E_{Y_1}[v(Y_1; \btheta_0)^2] < +\infty \quad {\rm and} \quad \E_{Y_1}\left[\left\|\frac{\partial}{\partial\theta_k} v(Y_1; \btheta_0)\right\|^2\right] < +\infty \quad \forall k.
\]
\item The sample size ratios $n_k/n_1$ converge to finite constants, i.e., $n_k / n_1 \to c_k \in (0, +\infty)$.
\end{enumerate} 

\vspace{5pt}
From Assumption 1, we have that the estimators $\widehat{\theta}_k$ are asymptotically normal, i.e., 
\[
\sqrt{n_k} (\widehat{\theta}_k - \theta_{0k}) \stackrel{d}{\to} \mathcal{N}(0, \Sigma_k).
\]
Moreover, they are asymptotically linear
\begin{equation}
\sqrt{n_k} (\widehat{\theta}_k - \theta_{0k}) = \frac{1}{\sqrt{n_k}} \sum_{i=1}^{n_k} \psi_k(Y_{ki}; \theta_{0k}) + o_p(1),
\label{eq:theta_1}
\end{equation}
where
\[
\psi_k(Y_{ki}; \theta_{0k}) = \mathcal{J}_k^{-1} \left(\frac{\partial}{\partial \theta_k} \log\left[f_k(Y_{ki}; \theta_{k})\right]\Big|_{\theta_{k} = \theta_{0k}} \right)
\]
with $\mathcal{J}_k$  being the observed information, $\E_{Y_k}[\psi_k(Y_{k}; \theta_{0k})] = 0$ and $\mathrm{Var}(\psi_k(Y_k; \theta_{0k})) = \Sigma_k$.

We consider the first-order Taylor expansion of  
$\widehat{\mathrm{SIK}}_A(Y_1;\widehat{\btheta})$ around the true parameter vector $\btheta_0$
\begin{eqnarray}
\widehat{\mathrm{SIK}}_A(Y_1;\btheta) &=& \widehat{\mathrm{SIK}}_A(Y_1;\btheta_0)+
\left[\frac{\partial}{\partial\btheta}\widehat{\mathrm{SIK}}_A(Y_1;\btheta_0)\right](\widehat{\btheta} - \btheta_0)+ o_p(\|\widehat{\btheta} - \btheta_0\|) \nonumber\\
&=& \widehat{\mathrm{SIK}}_A(Y_1;\btheta_0) + \sum\limits_{k = 1}^K \left[\frac{\partial}{\partial\theta_k}\widehat{\mathrm{SIK}}_A(Y_1;\btheta_0)\right](\widehat{\theta}_k - \theta_{0k})+ o_p(\| \widehat{\btheta} - \btheta_0 \|), \nonumber
\end{eqnarray}
where
\[
\widehat{\mathrm{SIK}}_A(Y_1;\btheta_0)= 1 - \frac{1}{n_1} \sum_{i=1}^{n_1} \min\left\{1, \max_{2 \leq k \leq K} \frac{f_k(Y_{1i}; \btheta_{0})}{f_1(Y_{1i}; \btheta_{0})}\right\}= 1-\frac{1}{n_1}\sum_{i=1}^{n_1} v(Y_{1i};\btheta_0).
\]
Note that $\widehat{\mathrm{SIK}}_A(Y_1;\btheta_0) \stackrel{p}{\to} \mathrm{SIK}(Y_1;\btheta_0).$ Subtracting the true value $\SIK(Y_1;\btheta_0)$ from both sides, we get
\begin{eqnarray}
\label{expansion2}
\widehat{\mathrm{SIK}}_A(Y_1;\widehat{\btheta}) - \mathrm{SIK}(Y_1;\btheta_0) &=& \widehat{\mathrm{SIK}}_A(Y_1;\btheta_0)- \mathrm{SIK}(Y_1;\btheta_0) \nonumber \\
&& + \: \sum\limits_{k=1}^K A_k(\widehat{\theta}_k - \theta_{0k}) + o_p(\| \widehat{\btheta} - \btheta_0 \|)
\label{eq:taylorexp2}
\end{eqnarray}
where
\[ 
A_k = \frac{\partial}{\partial\theta_k}\widehat{\mathrm{SIK}}_A(Y_1;\btheta)\Big|_{\btheta = \btheta_0}=\frac{1}{n_1}\sum_{i=1}^{n_1} \left\{- \frac{\partial}{\partial\theta_k}v(Y_1;\btheta)\Big|_{\btheta = \btheta_0}\right\}.
\]
Since
\[
A_k \stackrel{p}{\to} D_k=\E_{Y_1}\left\{-\frac{\partial}{\partial\theta_k}v(Y_1;\btheta) \Big|_{\btheta = \btheta_0}\right\},
\]
i.e., $A_k=D_k+o_p(1)$, from Assumption 4 we can rewrite Equation (\ref{eq:taylorexp2}) as
\begin{eqnarray}
\sqrt{n_1} \left(\widehat{\mathrm{SIK}}_A(Y_1;\widehat{\btheta})- \mathrm{SIK}(Y_1;\btheta_0)\right) &=& \sqrt{n_1}\left(-\frac{1}{n_1}\sum_{i=1}^{n_1} v(Y_{1i};\btheta_0) + \E_{Y_1}\left(v(Y_{1};\btheta_0)\right)\right) \nonumber\\ 
&& + \: \sqrt{n_1}\left(\sum\limits_{k=1}^K D_k(\widehat{\theta}_k - \theta_{0k})\right) + o_p(1), \nonumber
\end{eqnarray}
and using expression (\ref{eq:theta_1}) we have
\begin{eqnarray}
\sqrt{n_1} \left(\widehat{\mathrm{SIK}}_A(Y_1;\widehat{\btheta})- \mathrm{SIK}(Y_1;\btheta_0)\right) &=& \sqrt{n_1}\bigg(\frac{1}{n_1} \sum_{i = 1}^{n_1} \big\{-v(Y_{1i};\btheta_0) + \E_{Y_1}\left(v(Y_{1};\btheta_0)\right) \nonumber \\
&& + \: D_1 \psi_1(Y_{1i};\theta_{01}) \big\}\bigg) \nonumber\\ 
&& + \: \left(\sum\limits_{k=2}^K \frac{\sqrt{n_1}}{\sqrt{n_k}} D_k \sqrt{n_k}(\widehat{\theta}_k - \theta_{0k})\right) + o_p(1).
\label{eq:theta_2}
\end{eqnarray}
By CLT, the quantity $\frac{1}{n_1}\sum\limits_{i=1}^{n_1} \left\{-v(Y_{1i};\btheta_0) + \E_{Y_1}\left(v(Y_{1};\btheta_0)\right) + D_1 \psi_1(Y_{1i}; \theta_{01}) \right\}$ is asymptotically normal, i.e., 
\begin{equation}
\sqrt{n_1}\left(\frac{1}{n_1}\sum_{i=1}^{n_1} \left\{-v(Y_{1i};\btheta_0) + \E_{Y_1}\left(v(Y_{1};\btheta_0)\right) + D_1 \psi_1(Y_{1i};\theta_{01}) \right\}\right) \stackrel{d}{\to} \mathcal{N}\left(0,\omega^2\right), \nonumber
\end{equation}
where $\omega^2$ denotes the asymptotic variance. Since, $\sqrt{n_k}\left(\widehat{\theta}_k - \theta_{0k}\right) \stackrel{d}{\to} \mathcal{N}\left(0,\Sigma_k\right)$, by the independence of terms in (\ref{eq:theta_2}), it follows that
\begin{equation}
\sqrt{n_1} \left(\widehat{\mathrm{SIK}}_A(Y_1;\widehat{\btheta}) - \mathrm{SIK}(Y_1;\btheta_0)\right) \stackrel{d}{\to} \mathcal{N}(0, \sigma^2) \nonumber
\end{equation}
with
\begin{equation}
\sigma^2= \omega^2 + \Var \left(\sum_{k=2}^K \frac{\sqrt{n_1}}{\sqrt{n_k}} D_k \sqrt{n_k}(\widehat{\theta}_k - \theta_{0k})\right) = \omega^2 + \sum_{k = 2}^K \frac{1}{c_k} D_k^\top \Sigma_k D_k, \nonumber
\end{equation}
where $c_k = n_k/n_1$, with $k = 2, \ldots, K$. Then the variance of $\widehat{\mathrm{SIK}}_A(Y_1;\widehat{\btheta})$ is computed as
\[
\Var\left(\widehat{\mathrm{SIK}}_A(Y_1;\widehat{\btheta})\right) = \frac{\sigma^2}{n_1}= \frac{\omega^2}{n_1} + \sum_{k=2}^K \frac{1}{n_k} D_k^\top \Sigma_k D_k.
\]

The variance of $\widehat{\mathrm{SIK}}_A(Y_1;\widehat{\btheta})$ can then be estimated as
\begin{equation}
\label{eq:var_P_est}
\frac{\widehat{\sigma}^2}{n_1} = \frac{\widehat{\omega}^2}{n_1} + \sum_{k = 2}^K \widehat{A}_k^\top \widehat{\mathcal{I}}_k^{-1} \widehat{A}_k,
\end{equation}
where $\widehat{\mathcal{I}}_k^{-1}$ is the inverse Fisher information matrix for $\widehat{\theta}_k$, \ \ $\widehat{A}_k = \frac{\partial}{\partial\theta_k}\widehat{\mathrm{SIK}}_A(Y_1; \btheta) \bigg|_{\btheta = \widehat{\btheta}}$ \  \ and
\begin{eqnarray}
\frac{\widehat{\omega}^2}{n_1} &=& \frac{1}{n^2_1} \widehat{\Var}
\left(\sum_{i=1}^{n_1} \left\{-v(Y_{1i};\btheta_0) + \E_{Y_1}\left(v(Y_{1};\btheta_0)\right) + D_1 \psi_1(Y_{1i}) \right\}\right) \nonumber \\
&=& \frac{1}{n^2_1} \sum_{i=1}^{n_1} \widehat{\Var}\left\{-v(Y_{1i};\btheta_0) + \E_{Y_1}\left(v(Y_{1};\btheta_0)\right) + D_1 \psi_1(Y_{1i}; \theta_{01}) \right\} \nonumber \\
&=& \frac{1}{n_1} \widehat{\Var}\left\{-v(Y_{1}; \btheta_0) + \E_{Y_1}\left(v(Y_{1}; \btheta_0)\right) + D_1 \psi_1(Y_{1}; \theta_{01}) \right\}. \nonumber
\end{eqnarray}
Since $\btheta_0$ is unknown, we can obtain an estimate by using the sample variance and the plug-in method, i.e., 
\begin{equation}
\label{eq:var_P_est_2}
\frac{\widehat{\omega}^2}{n_1} = \frac{1}{n_1} \frac{1}{n_1 - 1} \sum_{i = 1}^{n_1} \left(- v(Y_{1i}; \widehat{\btheta}) + \overline{v}(\widehat{\btheta}) + \widehat{A}_1 \psi_1(Y_{1i}; \widehat{\theta}_{1}) \right)^2,
\end{equation}
and $\overline{v}(\widehat{\btheta}) = \frac{1}{n_1} \sum\limits_{i = 1}^{n_1} v(Y_{1i}; \widehat{\btheta})$. The estimate (\ref{eq:var_P_est_2})  
is derived from the fact that
\begin{eqnarray}
\frac{1}{n_1} \sum_{i = 1}^{n_1}\left(- v(Y_{1i}; \widehat{\btheta}) + \overline{v}( \widehat{\btheta}) + \widehat{A}_1 \psi_1(Y_{1i}; \widehat{\theta}_{1}) \right) &=& 
\widehat{A}_1 \frac{1}{n_1} \sum_{i = 1}^{n_1} \psi_1(Y_{1i}; \widehat{\theta}_{1}) \nonumber \\
&=& \widehat{A}_1 \widehat{\mathcal{J}}_1^{-1} \frac{1}{n_1} \sum_{i = 1}^{n_1} \left(\frac{\partial}{\partial \theta_1} \log\left[f_1(Y_{1i}; \theta_{1})\right]\Big|_{\theta_{1} = \widehat{\theta}_{1}} \right) \nonumber \\
&=& 0 \nonumber.
\end{eqnarray}

\subsection{Appendix C}
Here we discuss the asymptotic normality of the proposed non-parametric SIK estimator (\ref{eq:SIK_emp}),
\[
\widehat{\mathrm{SIK}}_A = 1 - \frac{1}{n_1} \sum_{i=1}^{n_1} \min \left\{ 1, \max_{2 \leq k \leq K} \frac{\hat f_k(Y_{1i})}{\hat f_1(Y_{1i})} \right\},
\]
where
\[
\hat f_k(y) = \frac{1}{n_k h_k} \sum_{i=1}^{n_k}
\I\left( \frac{|Y_{ki} - y|}{h_k} \leq \frac{1}{2} \right),
\]
with the optimal bandwidth $h_k = 2\,\mathrm{IQR}_k \, n_k^{-1/3}$ chosen by rule of thumb. Define
\[
v(y;f_1,\ldots,f_K) := \min\left\{1, \max_{2\le k\le K}\frac{f_k(y)}{f_1(y)}\right\},
\]
and consider the following assumptions:
\begin{enumerate}
\item 
Each $f_k$ is Lipschitz and bounded: $0 < m \le f_k(y) \le M < +\infty$. In particular, $f_1(y)$ is bounded away from $0$.

\item For $f_1$-almost every $y$, $\max_{2\le k\le K} \frac{f_k(y)}{f_1(y)} \neq 1$, and the argmax over $k \ge 2$ is unique.

\item For each $k,\ k' \ \ge 2$, ${n_k}/{n_{k'}}\to c_{k,k'} \in (0, +\infty)$. Moreover, $n_2^{1/3} = o\left(n_1^{1/2}\right)$.
\end{enumerate}

\noindent
In this framework, we can write
\begin{eqnarray}
\widehat{\mathrm{SIK}}_A - \mathrm{SIK} &=& -\left\{ \frac{1}{n_1}\sum_{i=1}^{n_1}v(Y_{1i};\widehat f) - \E_{Y_1}[v(Y;f)] \right\} \nonumber \\
&=& -\frac{1}{n_1}\sum_{i=1}^{n_1}\!\big(v(Y_{1i};\widehat f)-v(Y_{1i};f)\big) -
\left\{ \frac{1}{n_1}\sum_{i=1}^{n_1}v(Y_{1i};f) - \E_{Y_1}[v(Y;f)] \right\}, \nonumber
\end{eqnarray}
where the notation is simplified because 
$v(y;f_1,\ldots,f_K)$ is denoted more simply as $v(y;f)$.

Now, let
\[
D_n := -\frac{1}{n_1}\sum_{i=1}^{n_1}\big[v(Y_{1i};\widehat f) - v(Y_{1i}; f)\big],
\qquad
B_n := -\left\{ \frac{1}{n_1}\sum_{i=1}^{n_1}v(Y_{1i};f) - \E_{Y_1}[v(Y;f)] \right\}.
\]
Since $Y_{1i}$ are i.i.d.\ with density $f_1$ and
$v(Y;f)$ is bounded,
\[
\sqrt{n_1} B_n \stackrel{d}{\to} \mathcal{N}(0,\Var_{Y_1}[v(Y;f)]).
\]
Define for each $y$ and each $k\ge2$: $R_k(y) := \frac{f_k(y)}{f_1(y)}$, $\widehat{R}_k(y) := \frac{\widehat{f}_k(y)}{\widehat{f}_1(y)}$. Let ${\cal M}(\cdot):=\min\{1,\cdot\}$, and note that for any real $a,b$,
$
|{\cal M}(a) - {\cal M}(b)| \le |a-b|,
$
and for maxima, $\Big|\max_{k} a_k - \max_{k} b_k\Big|\le \max_k |a_k - b_k|$. Therefore,
\begin{eqnarray}
\sup_{y \in \bcr} \big|v(y;\widehat f) - v(y;f)\big| &=& \sup_{y \in \bcr}\Big|{\cal M}\Big(\max_{2\le k \le K} \widehat{R}_k(y)\Big) - {\cal M}\Big(\max_{2\le k\le K} R_k(y)\Big)\Big| \nonumber \\
&\le& \sup_{y \in \bcr}\Big|\max_{2\le k\le K} \widehat{R}_k(y)-\max_{2\le k\le K} R_k(y)\Big| \nonumber \\
&\le& \max_{2\le k\le K}\sup_{y \in \bcr} \big|\widehat{R}_k(y) - R_k(y)\big|. \nonumber
\end{eqnarray}
Now write
\[
\widehat{R}_k(y)-R_k(y) = \frac{\widehat{f}_k(y) - f_k(y)}{\widehat{f}_1(y)} + f_k(y)\Bigg(\frac{1}{\widehat{f}_1(y)}-\frac{1}{f_1(y)}\Bigg).
\]
Taking suprema and using the triangle inequality,
\[
\sup_{y \in \bcr}|{\widehat{R}}_k(y) - R_k(y)| \le \frac{\sup_{y \in \bcr}|\widehat{f}_k(y) - f_k(y)|}{\inf_{y \in \bcr}\widehat{f}_1(y)} + \sup_{y \in \bcr} f_k(y) \, \sup_{y \in \bcr}\Bigg|\frac{1}{\widehat{f}_1(y)} - \frac{1}{f_1(y)}\Bigg|.
\]
As a consequence,
\[
|D_n| \le  \frac{1}{n_1}\sum_{i=1}^{n_1}\sup_{y \in \bcr} \big|v(y;\widehat{f}) - v(y;f)\big| \le \frac{1}{n_1}\sum_{i=1}^{n_1} \max_{2\le k\le K}\sup_{y \in \bcr} \big|\widehat{R}_k(y) - R_k(y)\big| = O_p\!\left(n_2^{-1/3}\right), 
\]
by assumptions 1 and 3, and result in \citet{jiang2017uniform}: $\sup_{y \in \bcr} |\widehat f_k(y) - f_k(y)| = O_p(n_k^{-1/3})$.
Then, still using assumption 3,  
$\sqrt{n_1}D_n=o_p(1)$.
It follows that
$$
\sqrt{n_1}(\widehat{\mathrm{SIK}}_A - \mathrm{SIK}) = \sqrt{n_1}B_n + \sqrt{n_1}D_n = \sqrt{n_1}B_n + o_p(1) \stackrel{d}{\to} \mathcal{N}(0,\Var_{Y_1}[v(Y;f)]).
$$

\end{document}